\documentclass[sigconf, nonacm, screen]{acmart}
\usepackage{hyperref}
\usepackage[inline]{enumitem}
\usepackage{subcaption}
\usepackage{xcolor}
\usepackage{nicematrix}
\usepackage{booktabs}
\usepackage{tabularx}
\usepackage{cleveref}
\usepackage[normalem]{ulem}
\usepackage[newfloat=true,frozencache=true]{minted}

\newcolumntype{R}{>{\raggedleft\arraybackslash}X}

\def\GeomeanGuardedIntegers{1.38$\times$}
\def\GeomeanVerifiedIntegers{1.40$\times$}
\def\BestGeomeanIntegers{\GeomeanVerifiedIntegers}

\def\AverageGuardOverheadIntegers{11~ns}
\def\GeomeanPctGuardOverheadIntegers{5.5\%}

\def\GeomeanGuardedStrings{1.86$\times$}
\def\GeomeanVerifiedStrings{1.82$\times$}
\def\BestGeomeanStrings{\GeomeanGuardedStrings}

\def\AverageGuardOverheadStrings{71~ns}
\def\GeomeanPctGuardOverheadStrings{24\%}

\def\GeomeanVerifiedIntegerCost{14\%}
\def\GeomeanVerifiedStringCost{27\%}

\newcommand{\sparagraph}[1]{\vspace{1mm}\noindent {\bf #1}}
\newcommand{\thesystem}{\textsc{Syndex}}

\usepackage{overpic}
\usepackage{tikz}
\newcommand*\captionlabel[1]{%
  \tikz[baseline=(char.base)]{%
    \node[shape=circle,fill=white,draw=black,inner sep=1.5pt, outer sep=5pt] (char) {%
      \textcolor{black}{\scriptsize \textsf{#1}}};
}}

\begin{document}
\title{The Case for Synthesizing Dataset-Specific Indexes}

\author{Geoffrey X. Yu}
\orcid{0009-0005-3186-1465}
\affiliation{%
  \institution{MIT}
  \city{Cambridge}
  \state{MA}
  \country{USA}
}
\email{geoffxy@mit.edu}

\author{Ryan Marcus}
\orcid{0000-0002-1279-1124}
\affiliation{%
  \institution{University of Pennsylvania}
  \city{Philadelphia}
  \state{PA}
  \country{USA}
}
\email{rcmarcus@seas.upenn.edu}

\author{Tim Kraska}
\orcid{0009-0003-2414-2759}
\affiliation{%
  \institution{MIT}
  \city{Cambridge}
  \state{MA}
  \country{USA}
}
\email{kraska@mit.edu}

\begin{abstract}
A longstanding theme in the design of index data structures is specialization:
exploiting properties of the workload, dataset, and operating environment to
achieve better performance.
However, most existing index structures only specialize \emph{within}
constrained human-defined design spaces (e.g., fitting CDF models in learned
indexes, or selecting node sizes in an adaptive radix tree).
Recent advances in large language models (LLMs) offer an opportunity to take
this specialization to the extreme: can we automatically synthesize an entire
index implementation tailored to an individual dataset?
We present \thesystem{}: a system that synthesizes and optimizes
dataset-specific read-only indexes for lower-bound queries over sorted data.
\thesystem{} guarantees the functional correctness of its generated indexes
through either a lightweight runtime correctness check with a trusted fallback,
or automated formal verification of the synthesized code.
Our evaluation on real-world integer and string datasets shows that \thesystem{}
indexes achieve geomean lookup speedups of \BestGeomeanIntegers{} and
\BestGeomeanStrings{}, respectively, over human-designed indexes that use
comparable amounts of space.
\end{abstract}

\maketitle

\section{Introduction}
Database indexes are fundamental data structures used to accelerate search over
structured data.
Over the decades, researchers have proposed many index structure designs aimed
at improving performance or space usage~\cite{art-leis13, learnedindex-kraska18,
masstree-mao12, radixstringspline-spector21, hot-binna18, btree-bayer72}. A
common thread underlying these designs is that they \emph{specialize} to some
property of the expected data, workload, or operating environment.
For example, B-trees use nodes with high fanout to reduce the number of I/Os
required in a search~\cite{btree-bayer72}, the adaptive radix tree (ART) uses
different node sizes to reduce space usage~\cite{art-leis13}, and learned
indexes exploit the data distribution to quickly predict the position of a
key~\cite{learnedindex-kraska18}.
However, the extent to which these indexes can specialize is constrained by
their human-designed strategies: ART selects between predefined node
sizes~\cite{art-leis13}, while learned indexes fit models to the data
distribution~\cite{sosd-marcus20, learnedindex-kraska18}.
Similarly, approaches that automate the design of index structures explore
search spaces comprising predefined design
primitives~\cite{datacalculator-idreos18, selix-han26, gene-dittrich21}.
Recent advances in large language models (LLMs) and coding agents offer an
opportunity to take this specialization to the extreme: can we automatically
synthesize an index implementation tailored to a specific dataset?

A key challenge to making LLM-synthesized indexes practical is ensuring their
\emph{functional correctness}.
Unlike human-designed indexes, which are implemented and carefully validated
once but used across many datasets, an LLM-synthesized index is generated for
one specific dataset, making manual validation impractical.
Establishing correctness through testing alone would require exhaustive testing,
which is also impractical given the large and potentially unbounded search key
domain (e.g., strings).
We therefore need a way to automatically get correctness guarantees for
synthesized indexes without foregoing the performance benefits of
specialization.

\begin{figure}[t]
  \begin{overpic}[width=\columnwidth, clip, trim={0in 0.39in 0in
    0in}]{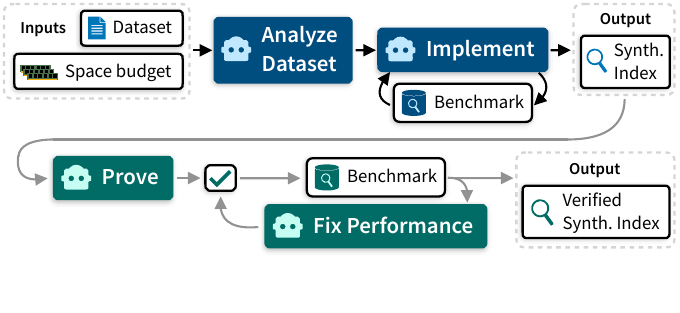}
    \put(-1,35){\captionlabel{A}} % Inputs
    \put(29,34){\captionlabel{B}} % Analyze
    \put(53.5,33){\captionlabel{C}} % Implement
    \put(80,24){\captionlabel{D}} % Benchmark
    \put(83,35){\captionlabel{E}} % Output
    \put(5.5,13){\captionlabel{F}} % Prove
    \put(30.25,14.75){\captionlabel{G}} % Check
    \put(43,13.5){\captionlabel{H}} % Benchmark before fixing
    \put(69.5,1){\captionlabel{J}} % Fix performance
    \put(76.5,12){\captionlabel{K}} % Output (verified)
  \end{overpic}
  \vspace{-2em}
  \caption{The \thesystem{} agentic workflow. The teal pipeline
  represents the extra steps used for formal verification.}
  \label{fig:workflow}
\end{figure}

In this paper, we present \thesystem{}: a system for automatically synthesizing
purpose-built read-only indexes for individual datasets. Informally, given a
sorted array $A$ of integers or strings and space budget $B$, \thesystem{}
synthesizes a function $L_{A, B}(k)$ that returns the logical position of the
first element in $A$ that is greater than or equal to $k$ (a ``lower-bound''
search), using at most $B$ bytes of additional space.
\thesystem{} uses an agentic workflow to analyze the dataset and iteratively
implement, benchmark, and optimize the index.

\thesystem{} guarantees the functional correctness of its synthesized indexes
using two complementary techniques:
\begin{enumerate}[leftmargin=*]
\item \textbf{Runtime guards.}
\thesystem{} leverages the sortedness of the underlying data $A$ to efficiently
check if the position returned by the synthesized index is correct, falling back
to a binary search if the check fails.
This approach simplifies synthesis since the agent only needs to implement and
optimize the index structure, but introduces per-query checking overhead and
possible expensive fallbacks to binary search.

\item \textbf{Formal verification.}
\thesystem{} can alternatively use an agent to construct a machine-checked proof
of correctness for the synthesized index in Verus~\cite{verus-lattuada23}.
This approach eliminates the overhead from runtime correctness checks but can
increase synthesis costs and limit the specialization techniques available to
the agent to those supported by the verification framework.
\end{enumerate}
\thesystem{} offers both techniques to accommodate applications with different
constraints on synthesis cost, query latency, and tolerance to runtime
fallbacks.

We present experimental results demonstrating the potential of synthesized
indexes across seven real-world integer~\cite{sosd-kipf19} and string
datasets~\cite{examiner-dataset, urls-dataset, wiki-dataset}. We compare the
\thesystem{} indexes' lower-bound query performance to human-designed
indexes~\cite{art-leis13, stxbtree, sosd-marcus20,
radixstringspline-spector21}.
Across integer datasets, \thesystem{}'s guarded and verified indexes achieve
\GeomeanGuardedIntegers{} and \GeomeanVerifiedIntegers{} geomean speedups
respectively over the fastest baseline variant that uses at most 50\% more
space.
Similarly on string datasets, \thesystem{}'s guarded and verified indexes
achieve \GeomeanGuardedStrings{} and \GeomeanVerifiedStrings{} geomean speedups
respectively.

\sparagraph{Contributions.}
In summary, we make the following contributions:
\begin{itemize}[leftmargin=*]
  \item \thesystem{}: An LLM-driven system that automatically synthesizes
    dataset-specific read-only indexes within a given space budget.
  \item Two automated and practical approaches for guaranteeing the functional
    correctness of synthesized indexes, based on runtime guards and automated
    formal verification.
  \item An evaluation of \thesystem{}'s indexes over seven real-world
    datasets, demonstrating their performance benefits and characterizing the
    costs of our functional correctness guarantees.
\end{itemize}

\section{Synthesizing Indexes Using \thesystem{}}
In this section, we describe \thesystem{}'s agentic pipeline and its techniques
for guaranteeing functional correctness.

\subsection{Synthesis Workflow}
\Cref{fig:workflow} shows \thesystem{}'s agentic workflow. It consists of two
stages: (i) a synthesis stage (shown in blue on top), and (ii) an optional
verification stage (shown in teal on the bottom). Here, we focus on the
synthesis stage; we discuss the verification stage in \Cref{sec:verification}.

Given a dataset and space budget~\captionlabel{A}, \thesystem{} first runs an
analysis agent~\captionlabel{B} that examines the dataset and searches for
properties it can potentially exploit in an index. This analysis runs at most
once per dataset and is reused on subsequent \thesystem{} invocations on the
same dataset (e.g., for different space budgets).

After the analysis, \thesystem{} invokes an implementation
agent~\captionlabel{C} that implements the function $L_{A,B}$. We have the agent
generate Rust. We then benchmark the implementation~\captionlabel{D} to measure
its performance. We run this implement-then-benchmark step in a loop, asking the
agent to improve the performance of $L_{A,B}$ while providing the measured
performance of the best implementation found so far. We run this loop up to $N$
times, stopping if we have made $M$ tries without a performance improvement
larger than $P$ percent.
In this paper, we use $N = 10$, $M = 3$, and $P = 5\%$.
\thesystem{} returns the index (i.e., the $L_{A,B}$ implementation) with the
lowest measured time~\captionlabel{E}.

\subsection{Runtime-Guarded Functional Correctness}\label{sec:guard}
\thesystem{} guarantees the functional correctness of its synthesized indexes
using a runtime ``correctness guard''~\cite{correctnessfirewalls-marcus26}.
This runtime guard prevents incorrect query results, but not arbitrary
misbehavior of the synthesized code (e.g., memory corruption).
Concretely, if the synthesized $L_{A, B}(k)$ returns position $p$, we check that
\begin{align}
\label{eqn:bound}
\begin{split}
& 0 \le p \le |A| \\
\land & \left(p=0 \lor A[p-1] < k\right) \\
\land & \left(p=|A| \lor k \le A[p] \right)
\end{split}
\end{align}
If this predicate is satisfied, we return $p$, otherwise we fall back to binary
search on $A$.
This check imposes some runtime overhead (additional comparison and branch
instructions) but is a $O(1)$ operation and guarantees that $L_{A,B}(k)$ is
functionally correct. Stated precisely, if $L_{A,B}(k)$ terminates and returns a
position, then $G(L_{A,B}(k))$ returns the correct lower bound position of $k$
in $A$, where $G(\cdot)$ represents the guard with fallback.

\subsection{Verified Functional Correctness}\label{sec:verification}
\thesystem{} also supports formally verifying that the generated index is
functionally correct. We leverage Verus~\cite{verus-lattuada23}, which is a tool
for verifying the correctness of code written in Rust. At a high level, we
specify $L_{A,B}$'s correctness using Hoare logic (pre- and post-conditions
written in first order logic) and conceptually, we have the LLM generate a proof
that, assuming the pre-condition, the synthesized code guarantees the
post-condition. This proof is then checked using Verus.

\sparagraph{Correctness specification.}
We require each synthesized index to satisfy the Hoare triple in
\Cref{eqn:lower-bound-pre-post}. Informally, the triple specifies that given a
sorted array, if $L_{A,B}(k)$ terminates and returns a position $p$, then $p$
satisfies the lower-bound correctness predicate. 
\begin{equation}
  \{\operatorname{\mathbf{Sorted}}(A)\} \quad
  p \gets L_{A, B}(k) \quad
  \{\operatorname{\mathbf{CorrectLB}}(A,k,p)\}
  \label{eqn:lower-bound-pre-post}
\end{equation}
We define sortedness and the correctness of a lower-bound result using the
predicates in \Cref{eqn:sorted,eqn:correct-lower-bound} respectively.
\begin{equation}
  \operatorname{\mathbf{Sorted}}(A)
  \overset{\mathrm{def}}{=}
  \forall i,j \in \mathbb{Z},\;
  0 \le i < j < |A|
  \implies A[i] \le A[j]
  \label{eqn:sorted}
\end{equation}
\begin{equation}
  \begin{aligned}
    \operatorname{\mathbf{CorrectLB}}(A,k,p) \overset{\mathrm{def}}{=} \;
    & 0 \le p \le |A| \\
    &\land \; \forall i \in [0,p): A[i] < k \\
    &\land \; \forall i \in [p,|A|): k \le A[i]
  \end{aligned}
  \label{eqn:correct-lower-bound}
\end{equation}
The $\mathrm{CorrectLB}(A, k, p)$ predicate states that the position $p$ must be
to the first element in the array $A$ that is greater than or equal to the
key $k$, or to $|A|$ if the key is greater than all elements in $A$.

\sparagraph{Verification workflow.}
The bottom of \Cref{fig:workflow} depicts \thesystem{}'s verification workflow.
When a verified index is requested, \thesystem{} starts by running its synthesis
workflow (\captionlabel{A}--\captionlabel{E}) but restricting its implementation
to Verus-supported language features (e.g., floating point is not supported).
Once it has an optimized (but unverified) index~\captionlabel{E}, \thesystem{}
launches a proving agent~\captionlabel{F} that annotates the $L_{A, B}$
implementation with proof code so that Verus can prove that the CorrectLB
post-condition is satisfied.
After the prover completes, we run the Verus checker~\captionlabel{G} to verify
that the proof is accepted. Before returning the code to the user, we benchmark
the resulting index code and compare its performance to the unverified version
to check for performance regressions~\captionlabel{H}. These regressions may
occur if the agent has modified the code to help it complete its proofs. If the
performance has degraded above some threshold $D$ (we use $D = 20\%$), we invoke
a fixer agent to adjust the verified code to attempt to restore
performance~\captionlabel{J}. This agent tries at most $M$ times, we use $M =
3$. Finally, \thesystem{} returns the verified index
implementation~\captionlabel{H}.

\sparagraph{Soundness and completeness.}
\thesystem{}'s verification pipeline is sound, based on the soundness of
Verus~\cite{verus-lattuada23}. However, \thesystem{}'s verification pipeline is
not necessarily complete; some correct indexes may not be
verifiable (e.g., Verus relies on an SMT solver to prove assertions, which
can time out, or the agent may not find a proof). In our experiments
(\Cref{sec:evaluation}), \thesystem{} was able to verify all of its index
implementations. If \thesystem{} is unable to verify an implementation, it can
fall back to using a runtime guard (\Cref{sec:guard}).

\begin{figure*}[t]
  \includegraphics[width=\textwidth]{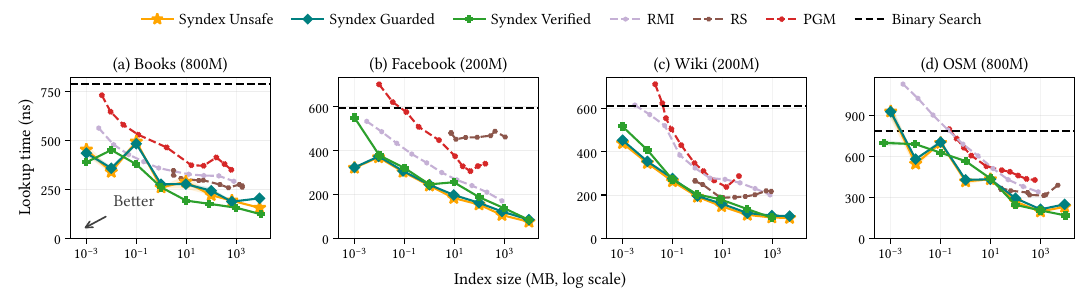}
  \vspace{-2em}
  \caption{\thesystem{}-synthesized indexes' lookup latency on integers compared
    to learned indexes.}
  \label{fig:e2e-integers}
\end{figure*}

\section{Evaluation}\label{sec:evaluation}
Our evaluation seeks to answer the following questions:
\begin{itemize}[leftmargin=*]
  \item How do synthesized indexes compare to human-designed indexes on integer
  and string data? (\Cref{sec:eval-e2e-integers,sec:eval-e2e-strings})
  \item What is the performance overhead of \thesystem{}'s correctness
  guarantees? (\Cref{sec:eval-e2e-integers,sec:eval-e2e-strings})
  \item What is the cost of synthesizing these indexes? (\Cref{sec:eval-cost})
\end{itemize}

\sparagraph{Experimental setup.}
We run all experiments on a machine with two 20-core Intel Xeon Gold 6230 CPUs
with 256 GiB of memory in total. We run all experiments on the same NUMA node.
For synthesis, we use GPT-6.1~Sol~\cite{gpt-6.1-sol} with high reasoning. Unless
otherwise noted, for all performance measurements, we run each experiment three
times and report the median.

\subsection{Integers}\label{sec:eval-e2e-integers}

\sparagraph{Datasets and workload.}
We evaluate \thesystem{} on the four real-world integer datasets in
SOSD~\cite{sosd-marcus20, sosd-kipf19}: \texttt{books}, \texttt{facebook},
\texttt{wiki}, and \texttt{OSM}.
We run a 10 million positive key lookup workload.

\sparagraph{Baselines.}
We compare \thesystem{}'s indexes against a recursive model index
(RMI)~\cite{sosd-marcus20}, radix spline (RS)~\cite{radixspline-kipf20}, and the
piecewise geometric model index (PGM)~\cite{pgm-ferragina20}. All three
baselines are human-designed learned indexes. The RMI and RS are read-only
indexes, whereas PGM supports writes. \thesystem{}'s synthesized indexes are
read-only.

\sparagraph{\thesystem{} variants.}
We compare three \thesystem{} variants:
\begin{enumerate*}[label=(\roman*)]
  \item ``\thesystem{} Unsafe,'' which represents a synthesized index with no
  correctness guarantees;
  \item ``\thesystem{} Guarded,'' which represents a synthesized index using a
  runtime guard (\Cref{sec:guard}); and
  \item ``\thesystem{} Verified,'' which represents a synthesized index whose
  functional correctness has been proven and verified using Verus
  (\Cref{sec:verification}).
\end{enumerate*}

\sparagraph{Results.}
\Cref{fig:e2e-integers} shows each index's lookup time on all four datasets
versus the size of the index in log scale. Here, the bottom left is better. We
show the lookup time achieved by binary search (requires no extra space) in
using a dashed black line.
We implement a lookup for key $k$ by running the lower-bound function
$L_{A,B}(k)$ and returning found iff $A[p] = k$.
From these results, we draw the following conclusions.

\textbf{\thesystem{} indexes outperform the human-designed learned indexes at
nearly all index sizes across all four datasets.}
Across all configurations, \thesystem{}'s guarded (verified) indexes achieve a
\GeomeanGuardedIntegers{} (\GeomeanVerifiedIntegers{}) geomean lookup speedup
over the next best comparable index baseline.
Here, the next best comparable index is the index variant with the lowest lookup
time whose size is within a factor of $k$ of the \thesystem{} index. We use $k =
1.5$, meaning we compare against all index variants that use up to 50\% more
space.
These speedups suggest that \thesystem{} is able to leverage properties of the
dataset to achieve faster lookup performance. We look at a few examples of
\thesystem{}'s indexes in \Cref{sec:index-examples}.

\textbf{The runtime correctness guard imposes an average overhead of
\AverageGuardOverheadIntegers{}, or \GeomeanPctGuardOverheadIntegers{}.}
This overhead comes from the extra instructions used to check the guard
condition (\Cref{eqn:bound}). The values at $A[p - 1]$ and $A[p]$ are likely
already in the cache, which makes this an inexpensive operation.
In all our experiments, the guard condition was never violated, consequently we
never needed to use the binary search fallback.

\textbf{Depending on the dataset, the verified indexes can be slower or faster
than the \thesystem{} variants with no guarantees.}
On the Facebook and Wiki datasets, the verified indexes are 21\% and 11\%
slower than their guarded variants respectively on average. However, on the
Books and OSM datasets, the verified indexes are 14\% and 2.6\% faster than the
\thesystem{} variants respectively on average.
Recall that \thesystem{}'s verified indexes are written in Verus, which is a
subset of Rust. Thus, not all Rust index implementations are expressible in
Verus, which explains the slowdowns relative to the bare \thesystem{} indexes on
the Facebook and Wiki datasets.
On Books and OSM, we hypothesize that the verified indexes perform better on
average because the synthesis agent simply failed to find the same strategy used
in the verified implementations.
We are working on improving the synthesis pipeline's robustness.

\subsection{Strings}\label{sec:eval-e2e-strings}
\begin{figure*}[t]
  \includegraphics[width=\textwidth]{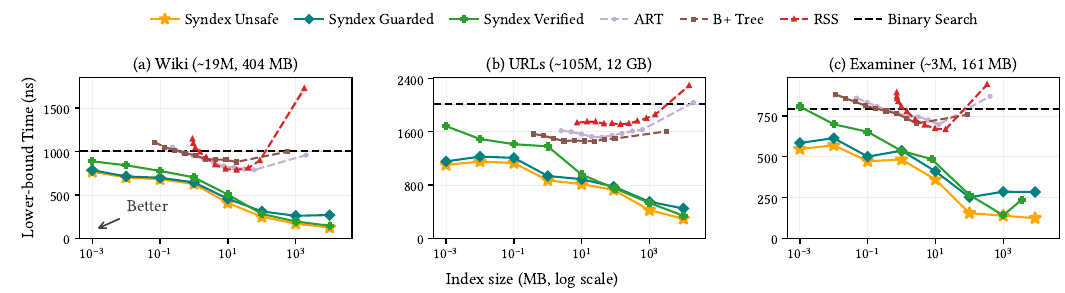}
  \vspace{-2em}
  \caption{\thesystem{}-synthesized indexes' lower-bound lookup latency on strings compared
    to general-purpose baselines.}
  \label{fig:e2e-strings}
\end{figure*}

\sparagraph{Datasets and workloads.}
We evaluate \thesystem{} on three real-world string datasets:
\begin{enumerate*}[label=(\roman*)]
  \item Wikipedia article titles (19 M strings, 404 MiB)~\cite{wiki-dataset},
  \item URLs (105 M strings, 12 GiB)~\cite{urls-data1, urls-dataset,
    urls-data2}, and
  \item headlines from the Examiner (3 M strings, 161
    MB)~\cite{examiner-dataset}.
\end{enumerate*}
We run a lower-bound query workload comprising 80\% positive lookups and 20\%
negative lookups. We run 10 million queries on the Wiki and URLs datasets and 2
million queries on the Examiner dataset.

\sparagraph{Baselines.}
We compare \thesystem{}'s indexes against radix string spline
(RSS)~\cite{radixstringspline-spector21}, ART~\cite{art-leis13}, and the STX B+
Tree~\cite{stxbtree} (an in-memory B+ Tree). Among these baselines, RSS is the
only human-designed learned index and is read-only. The other baselines are
general purpose indexes that also support writes.
We store the underlying sorted string dataset in a contiguous packed buffer and
represent the strings using string views (a pointer into the buffer and length).
All index baselines use the same string and dataset representation.

\sparagraph{\thesystem{} variants.}
We evaluate the same variants as described in \Cref{sec:eval-e2e-integers}:
\thesystem{} Unsafe, \thesystem{} Guarded, and \thesystem{} Verified.

\sparagraph{Results.}
\Cref{fig:e2e-strings} shows each index's lower bound search time on all three
indexes versus the size of the index in log scale. Like before, the bottom left
is better. We also show the lower bound time achieved by binary search (requires
no extra space) using a dashed black line.
From these results we draw the following conclusions.

\textbf{\thesystem{} indexes outperform all human-designed index baselines
across all space budgets.}
Across all configurations, \thesystem{}'s guarded (verified) indexes achieve a
\GeomeanGuardedStrings{} (\GeomeanVerifiedStrings{}) geomean lookup speedup
over the next best comparable index baseline.
Like in our integer evaluation (\Cref{sec:eval-e2e-integers}), here we also use
$k = 1.5$. This means we compare \thesystem{}'s indexes against the best
baseline index variant that uses up to 50\% more space.
\thesystem{}'s string indexes achieve larger speedups compared to its integer
indexes because there is more headroom for improvement: strings have variable
lengths and can have more exploitable patterns (e.g., skipping the leading
``http://'' in a URL).
We look at examples of \thesystem{}'s string indexes in
\Cref{sec:index-examples}.

\textbf{The runtime correctness guard imposes an average overhead of
\AverageGuardOverheadStrings{}, or \GeomeanPctGuardOverheadStrings{}.}
The guard overhead is higher on strings compared to integers because strings
have variable lengths (i.e., they can be longer than a 64-bit integer), making
them more expensive to compare.
Like our integer indexes, the guard condition was never violated in our
experiments. So we never needed to use the binary search fallback.

\textbf{The verified indexes are 1.27$\times$ slower (geomean) relative to the
\thesystem{} Unsafe variants.}
The slowdowns vary across datasets: on Wiki it is 1.16$\times$, on URLs it is
1.27$\times$, and on Examiner it is 1.37$\times$ (all geomean across the space
budget variants).
As discussed in \Cref{sec:eval-e2e-integers}, \thesystem{}'s verified indexes
are written in Verus, which is a subset of Rust. Not all Rust index
implementations are expressible in Verus, which explains the different performance.

\subsection{Cost Breakdowns}\label{sec:eval-cost}
\begin{table}[t]
\caption{Total synthesis cost, in USD as of November 2026, per dataset and
  space budget for the \emph{guarded} indexes.}
\label{tbl:cost-guarded}
\vspace{-0.5em}
\small
\begingroup
\setlength{\tabcolsep}{3pt}
\begin{NiceTabularX}{\columnwidth}{@{}X rrrrrrrr@{}}
\toprule
& \multicolumn{8}{c}{\textbf{Synthesis cost for each space budget (USD)}} \\
\cmidrule(l){2-9}
\textbf{Dataset} & 1~kB & 10~kB & 100~kB & 1~MB & 10~MB & 100~MB & 1~GB & 10~GB \\
\midrule
\Block[l,fill=black!5]{1-9}{Integer datasets} \\
\midrule
Books & 5.53 & 4.56 & 5.09 & 5.45 & 4.11 & 6.80 & 2.75 & 5.01 \\
FB & 4.81 & 1.88 & 4.11 & 5.72 & 4.18 & 4.25 & 3.53 & 3.44 \\
OSM & 7.92 & 5.36 & 3.73 & 7.02 & 4.47 & 4.70 & 4.96 & 2.66 \\
Wiki & 5.33 & 6.04 & 6.46 & 4.96 & 5.47 & 9.28 & 2.04 & 2.38 \\
\midrule
\Block[l,fill=black!5]{1-9}{String datasets} \\
\midrule
Examiner & 5.75 & 8.70 & 10.36 & 6.60 & 10.88 & 10.65 & 12.80 & 5.50 \\
URLs & 4.70 & 6.33 & 9.15 & 11.09 & 12.12 & 4.50 & 6.32 & 7.33 \\
Wiki & 2.79 & 5.79 & 5.21 & 4.74 & 8.41 & 5.39 & 4.20 & 13.55 \\
\bottomrule
\end{NiceTabularX}
\endgroup
\vspace{-1em}
\end{table}

Next, we look at the cost of synthesizing the indexes.
\Cref{tbl:cost-guarded,tbl:cost-verified} list \thesystem{}'s API cost when
generating the guarded and verified indexes respectively.
Recall from \Cref{fig:workflow} that \thesystem{} uses a two-stage pipeline: it
first synthesizes and optimizes an index implementation in Verus. After this
optimization terminates, it writes the proof. In \Cref{tbl:cost-verified}, we
show the costs associated with both stages.
We use GPT-6.1 Sol with high reasoning in all experiments.
From these results, we make the following observations.

For the guarded indexes, \thesystem{}'s costs range from \$1.88--\$9.28 with a
median of \$4.88 for integers and \$2.79--\$13.55 with a median of \$6.46 for
strings.
The synthesis cost will vary depending on the dataset and space budget. This is
because different datasets may have different optimization opportunities, and
larger space budgets present more room for sophisticated index structures.
String indexes are more expensive to synthesize because they are generally more
complex than integer indexes as they work with variable length data. Moreover,
strings can have more exploitable patterns (e.g., leveraging the structure in
URLs).

\begin{figure}
  \centering
  \begin{subfigure}{\columnwidth}
      \centering
      \includegraphics[width=\linewidth, clip, trim={0in 0.15in 0in
        0in}]{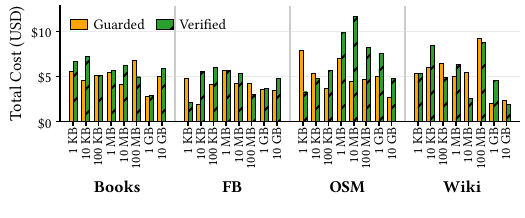}
      \caption{Integer Datasets}
      \label{fig:cost-compare-integers}
  \end{subfigure}

  \vspace{0.5em}

  \begin{subfigure}{\columnwidth}
      \centering
      \includegraphics[width=0.75\linewidth, clip, trim={0in 0.15in 0in
        0in}]{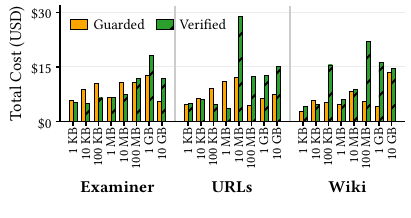}
      \caption{String Datasets}
      \label{fig:cost-compare-strings}
  \end{subfigure}
  \vspace{-2em}
  \caption{A comparison of the total costs (as of November 2026) of the guarded
  and verified indexes. On average, the verified integer and string indexes are
  \GeomeanVerifiedIntegerCost{} and \GeomeanVerifiedStringCost{} more expensive
  than the guarded indexes, respectively.}
  \label{fig:cost-compare}
\end{figure}

For the verified indexes, \thesystem{}'s costs range from \$1.93--\$11.66 with a
median of \$5.45 for integers and \$3.70--\$28.88 with a median of \$8.16 for
strings.
These costs are generally higher because \thesystem{} has to additionally write
proof code, which is non-trivial for complex index structures.
\Cref{fig:cost-compare} compares the guarded and verified variants' total costs
for each dataset and space budget configuration.
On average (geomean), the verified integer and string indexes are
\GeomeanVerifiedIntegerCost{} and \GeomeanVerifiedStringCost{} more expensive
than their guarded variant, respectively.
However, we note that the verified variants are not universally more expensive
than their guarded counterparts.

\begin{table*}[t]
\caption{The synthesis and proof writing dollar cost (as of November 2026) for
the \emph{verified} indexes. The synthesis agents generate code using
Verus-supported Rust language features only.}
\label{tbl:cost-verified}
\vspace{-0.5em}
\small
\begingroup
\setlength{\tabcolsep}{3pt}
\begin{NiceTabularX}{\textwidth}{@{} l l RRRRRRRR @{}}
\toprule
& & \multicolumn{8}{c}{\textbf{Synthesis cost plus proof writing cost for each space budget (USD)}} \\
\cmidrule(l){3-10}
\textbf{Dataset}
     & & 1~kB & 10~kB & 100~kB & 1~MB & 10~MB & 100~MB & 1~GB & 10~GB \\
\midrule
\Block[l,fill=black!5]{1-10}{Integer datasets} \\
\midrule
Books & & 5.52 + 1.19 & 6.25 + 0.95 & 3.80 + 1.29 & 4.88 + 0.76 & 4.82 + 1.40 & 4.57 + 0.37 & 2.33 + 0.54 & 4.61 + 1.25 \\
FB & & 1.81 + 0.31 & 3.91 + 1.69 & 5.50 + 0.55 & 5.18 + 0.48 & 5.01 + 0.29 & 2.67 + 0.32 & 2.94 + 0.68 & 3.07 + 1.67 \\
OSM & & 2.79 + 0.49 & 4.01 + 0.81 & 4.44 + 1.23 & 5.14 + 4.72 & 6.62 + 5.04 & 5.69 + 2.49 & 5.50 + 2.05 & 3.45 + 1.29 \\
Wiki & & 4.61 + 0.68 & 6.31 + 2.18 & 4.08 + 0.81 & 5.60 + 0.69 & 2.22 + 0.31 & 5.17 + 3.58 & 3.28 + 1.31 & 1.72 + 0.21 \\
\midrule
\Block[l,fill=black!5]{1-10}{String datasets} \\
\midrule
Examiner & & 3.89 + 1.24 & 3.78 + 1.18 & 5.66 + 0.82 & 5.21 + 1.46 & 4.40 + 3.12 & 8.60 + 3.26 & 8.43 + 9.84 & 5.44 + 6.30 \\
URLs & & 3.60 + 1.24 & 4.67 + 1.33 & 3.78 + 0.83 & 2.84 + 0.86 & 9.53 + 19.34 & 8.18 + 4.18 & 3.74 + 8.91 & 10.00 + 5.18 \\
Wiki & & 3.49 + 0.68 & 4.10 + 0.69 & 8.22 + 7.33 & 4.60 + 1.56 & 4.80 + 4.00 & 8.57 + 13.35 & 8.98 + 7.23 & 7.62 + 6.93 \\
\bottomrule
\end{NiceTabularX}
\endgroup
\vspace{-1em}
\end{table*}

\section{Index Examples}\label{sec:index-examples}
We now look at a few examples of the \thesystem{}-synthesized guarded indexes
and describe their dataset-specific indexing strategies.

\subsection{Integers}

\sparagraph{Wiki at 100~MB.}
The integer Wiki dataset consists of timestamps, with two interesting
properties: (i) its keys span only around 236 million integer values, and (ii)
duplicate values become more common at higher timestamps. We observed
\thesystem{} leveraging both of these properties.

For the 100~MB variant, \thesystem{} synthesized an index that encodes an exact
histogram over the dataset's integer range. It divides the key space into chunks
of 64 consecutive integers and stores a precomputed rank for each chunk (the
number of keys smaller than the chunk's starting value). Within each chunk it
encodes the number of occurrences of each integer.
To exploit the increase in duplicates at higher timestamps, the index partitions
the key space into four regions, using one bit per count in the first region,
two in the second, and so on up to four bits. A separate ``exception'' map
stores counts that exceed their region's representable range.
To allow for fast aggregation and space-efficiency, the index encodes these
counts using bitmaps. It allocates $n$ bitmaps where the $i$-th bitmap
represents the $i$-th bit in each count.
To answer a lower-bound query for a value $v$, the index directly computes
its corresponding chunk, and then uses the bitmaps to compute the number of
timestamps in the chunk less than $v$ (accounting for exceptions when
applicable). It adds this count to the chunk's precomputed rank to get the exact
lower-bound answer.

\sparagraph{Facebook at 1~MB.}
The Facebook dataset consists of integer keys with a ``dense core'' in the key
space and sparse outliers.
For the 1 MB variant, \thesystem{}'s synthesized index concentrates its space
budget on the dense region: it uses a ``directory structure'' to index the dense
region and falls back to binary search in the sparse region.
The directory structure divides the dense key space into equal-width bins and
stores a precomputed rank of each bin's starting point. Within each bin, the
index samples up to sixteen key at equally spaced ranks and stores a one-byte
approximation of their values. The idea is to further subdivide the bin's value
range into 256 partitions (representable using 1 byte) and store the partition
that contains the key.

To answer a lower-bound query for some value $v$, the index first determines the
region containing $v$. In the dense region, it derives $v$'s corresponding bin
and compares $v$ to the sixteen samples to construct a conservative search
interval. It then runs a binary search inside this interval to find the
lower-bound position. In the sparse region, it simply uses binary search.

\subsection{Strings}
\sparagraph{Examiner at 1 kB.}
The Examiner dataset consists of newspaper headlines. We observed \thesystem{}
exploiting patterns in the dataset, namely that many headlines start with the
word ``The.''

Concretely, for the variant with a 1~kB space budget, \thesystem{} generated a
two-level trie-like index with 881 prefix groups.
The index partitions the key space by the first character, with a special
partition for headlines beginning with ``The~'', and stores the logical
offset for each partition.
Within each partition, it further subdivides the space by the second character
in the key. To fit within the 1~kB limit, the index only stores one-byte offsets
for these second character subdivisions. These coarse offsets represent the
``chunk'' that the headlines fall into (e.g., chunks of 1000 headlines within
the partition), with the chunk size determined by the number of headlines in the
partition.

To run a lower-bound query, the code first checks if the key starts with
``The~'' or otherwise uses the first character to identify a partition. Then it
uses the second character to get an approximate offset within that partition.
The code then reconstructs an interval, rounding outward to ensure the search
range contains the headline. Within this interval, it runs a binary search to
find the key's lower-bound position.

\sparagraph{URLs at 10 MB.}
The URLs dataset consists of website URLs. Since the data is sorted, there are
clusters of long shared prefixes (e.g., multiple URLs with the same domain), and
we observed \thesystem{} exploiting the structure in the URL.

Specifically, for the variant with a 10~MB space budget, \thesystem{} generated
an index that partitions the URLs by authority (i.e.,
\texttt{http://<authority>/}), maps authorities to partitions using a perfect
hash table, and then builds a Patricia trie~\cite{patriciatrie-morrison68} over
sampled URLs within each partition.
For a lower-bound query, the index first uses the URL's authority to select a
partition and then uses the corresponding Patricia trie to construct a search
interval. The index then uses a longest common prefix (LCP)-aware binary search
within that interval to find the lower-bound position of the key.
The index special-cases queries that do not start with ``http://'' and returns 0
or $|A|$ according to their lexicographic order.
If the search key has an unknown authority, or one that cannot be extracted, the
index falls back to using a global sampled Patricia trie (if the space budget
permits one) followed by an LCP-aware binary search.

\section{Discussion}
\sparagraph{Scope of formal guarantees.}
While formal verification provides strong mathematical guarantees about program
behavior, these guarantees are limited by the scope of the formal models used
and the specific properties proven within those models.
\thesystem{} proves the functional correctness of its synthesized lower-bound
functions (\Cref{eqn:lower-bound-pre-post}) in Verus, but these guarantees do
not include other desirable non-functional properties, such as constraints on
the program's resource usage.
For example, in our initial experiments, we encountered an LLM-generated
verified \thesystem{} index that used the following Rust code:
\begin{minted}{rust}
let mut records = Box::new(
    [Record { base: 0, offsets: [0; 16] }; RECORDS]
);
\end{minted}
Although this code ultimately places the \texttt{Record} array on the heap, it
may first materialize the array on the stack. In our case, a large value of
\texttt{RECORDS} caused a stack overflow at runtime.
Disallowing such implementations requires reasoning about the program's stack
usage, which is beyond the scope of our current verification.
This example highlights the importance of understanding both what \emph{has}
been proven about a program and which properties can actually be expressed and
reasoned about within the underlying formal models.

\sparagraph{Performance fragility.}
A potential consequence of aggressive specialization is performance
fragility: small changes to the workload, dataset, or operating conditions may
lead to significant performance degradations. We observed this fragility in some
synthesized \thesystem{} indexes.
\thesystem{}'s string indexes access strings through a ``string view''-like
interface, where each string is represented by a pointer to the underlying data and a
length. During optimization, the \thesystem{} implementation agent noticed that
the string data was stored in a densely packed, contiguous array and generated
code that exploited this physical locality, falling back to a slower binary
search when this storage assumption no longer holds.
Future work is needed to ensure that synthesized indexes degrade gracefully
under changes to their workloads or operating conditions.

\sparagraph{Runtime guard vs. verification trade-offs.}
\thesystem{} offers two mechanisms for guaranteeing functional correctness: a
runtime guard~(\Cref{sec:guard}) or offline formal
verification~(\Cref{sec:verification}).
As discussed in \Cref{sec:evaluation}, neither approach is consistently better
than the other in terms of synthesis cost or performance.
While verification eliminates the runtime overhead of correctness checks,
verified indexes can be more expensive to synthesize and may not achieve the
same lookup performance as their guarded counterparts in some cases.
Thus the choice between the two mechanisms depends on the relative importance of
synthesis cost and lookup performance, as well as the underlying dataset.

\section{Related Work}
\sparagraph{Learned indexes.}
Learned indexes~\cite{learnedindex-kraska18} showed it was possible to
outperform general indexes by specializing the index structure to the underlying
data distribution.
Since the original paper, there have been many additional learned index variants
proposed for integers~\cite{radixspline-kipf20, sosd-marcus20, pgm-ferragina20,
alex-ding20} and strings~\cite{radixstringspline-spector21, lits-yang24,
sindex-wang20}.
\thesystem{}'s indexes can be thought of as learned indexes because they also
specialize to the dataset to achieve performance benefits. The key difference is
that \thesystem{} has more degrees of freedom: it is free to use any computable
strategy because it generates the index's code.
In contrast, human-designed learned indexes leverage pre-defined modeling
strategies to approximate the underlying data distribution (e.g., piecewise
linear functions~\cite{learnedindex-kraska18, pgm-ferragina20}).

\sparagraph{Automated index design.}
Prior work has explored automatically designing specialized indexes using
analytical models~\cite{datacalculator-idreos18}, genetic
algorithms~\cite{gene-dittrich21}, and deep reinforcement
learning~\cite{dynamicindex-wu22, selix-han26}.
\thesystem{} shares the same goal as these works, but instead studies how to
leverage LLMs to directly synthesize and optimize index implementations
specialized to a given dataset.

\sparagraph{LLM-driven system synthesis.}
\thesystem{} is also related to an emerging line of work that leverages LLMs to
synthesize specialized code for a task, including templated query
executors~\cite{gendbv-lao26, bespokeolap-wehrstein26, jetstreamv-balasingam26},
compression codecs~\cite{syncompress-iachnyk26}, cardinality
estimators~\cite{bespokecard-wehrstein26}, and general
systems~\cite{jitsys-liu26, ids-agarwal26}.
To our knowledge, \thesystem{} is the first to explore the use of LLMs to
generate dataset-specialized search indexes.

\sparagraph{Classical index structures.}
There is a rich body of work on index structures, of which we mention only a
small sample~\cite{art-leis13, btree-bayer72, masstree-mao12, hot-binna18,
csbtree-rao00, fast-kim10}.
Classical index structures leverage human-designed indexing strategies designed
for certain classes of workloads or operating environments. For example, a B+
Tree~\cite{btree-bayer72} uses high-fanout nodes for cache friendliness and I/O
efficiency. Similarly, ART~\cite{art-leis13} uses varying trie node sizes to
achieve space and cache efficiency on modern hardware.
\thesystem{} allows for further specialization as it can generate code
specifically for the underlying data, which includes leveraging any strategies
already used by such classical indexes.

\section{Conclusion}
We proposed \thesystem{}: a system for synthesizing dataset-specific indexes
supporting search over sorted data (integers and strings).
\thesystem{} guarantees the functional correctness of its generated indexes
using either inexpensive runtime guards or by generating a machine-checkable
proof.
Our experiments show that \thesystem{} can achieve geomean speedups of
\BestGeomeanIntegers{} and \BestGeomeanStrings{} over state-of-the-art integer
and string indexes respectively.
We hope that this work inspires future research on harnessing the coding
capabilities of LLMs towards generating specialized systems components.

\bibliographystyle{ACM-Reference-Format}
\bibliography{syndex}

%%% -*-BibTeX-*-
%%% Do NOT edit. File created by BibTeX with style
%%% ACM-Reference-Format-Journals [18-Jan-2012].

\begin{thebibliography}{36}

%%% ====================================================================
%%% NOTE TO THE USER: you can override these defaults by providing
%%% customized versions of any of these macros before the \bibliography
%%% command.  Each of them MUST provide its own final punctuation,
%%% except for \shownote{} and \showURL{}.  The latter two
%%% do not use final punctuation, in order to avoid confusing it with
%%% the Web address.
%%%
%%% To suppress output of a particular field, define its macro to expand
%%% to an empty string, or better, \unskip, like this:
%%%
%%% \newcommand{\showURL}[1]{\unskip}   % LaTeX syntax
%%%
%%% \def \showURL #1{\unskip}           % plain TeX syntax
%%%
%%% ====================================================================

\ifx \showCODEN    \undefined \def \showCODEN     #1{\unskip}     \fi
\ifx \showISBNx    \undefined \def \showISBNx     #1{\unskip}     \fi
\ifx \showISBNxiii \undefined \def \showISBNxiii  #1{\unskip}     \fi
\ifx \showISSN     \undefined \def \showISSN      #1{\unskip}     \fi
\ifx \showLCCN     \undefined \def \showLCCN      #1{\unskip}     \fi
\ifx \shownote     \undefined \def \shownote      #1{#1}          \fi
\ifx \showarticletitle \undefined \def \showarticletitle #1{#1}   \fi
\ifx \showURL      \undefined \def \showURL       {\relax}        \fi
% The following commands are used for tagged output and should be
% invisible to TeX
\providecommand\bibfield[2]{#2}
\providecommand\bibinfo[2]{#2}
\providecommand\natexlab[1]{#1}
\providecommand\showeprint[2][]{arXiv:#2}

\bibitem[Agarwal et~al\mbox{.}(2026)]%
        {ids-agarwal26}
\bibfield{author}{\bibinfo{person}{Shubham Agarwal}, \bibinfo{person}{Alexander
  Krentsel}, \bibinfo{person}{Shu Liu}, \bibinfo{person}{Mert Cemri},
  \bibinfo{person}{Audrey Cheng}, \bibinfo{person}{Rui Meng},
  \bibinfo{person}{Tomas Pfister}, \bibinfo{person}{Chun-Liang Li},
  \bibinfo{person}{Sylvia Ratnasamy}, \bibinfo{person}{Aditya Parameswaran},
  \bibinfo{person}{Matei Zaharia}, \bibinfo{person}{Ion Stoica}, {and}
  \bibinfo{person}{Mohsen Lesani}.} \bibinfo{year}{2026}\natexlab{}.
\newblock \showarticletitle{{Inductive Deductive Synthesis: Co-Evolving
  Code-and-Proof Generation}}. In \bibinfo{booktitle}{\emph{The Fortieth Annual
  Conference on Neural Information Processing Systems}}
  \emph{(\bibinfo{series}{{NeurIPS~'26}})}.
\newblock
\urldef\tempurl%
\url{https://openreview.net/forum?id=jp8UqwXlAw}
\showURL{%
\tempurl}


\bibitem[Amiri et~al\mbox{.}(2026)]%
        {correctnessfirewalls-marcus26}
\bibfield{author}{\bibinfo{person}{Mohammad~Javad Amiri},
  \bibinfo{person}{Carsten Binnig}, \bibinfo{person}{Andreas Kipf},
  \bibinfo{person}{Tim Kraska}, \bibinfo{person}{Ryan Marcus},
  \bibinfo{person}{Johannes Wehrstein}, \bibinfo{person}{Chenyuan Wu},
  \bibinfo{person}{Geoffrey~X. Yu}, {and} \bibinfo{person}{Zijie Zhao}.}
  \bibinfo{year}{2026}\natexlab{}.
\newblock \bibinfo{title}{Correctness Firewalls for Synthesized Database
  Components}.
\newblock
\showeprint[arxiv]{2611.05173}~[cs.DB]
\urldef\tempurl%
\url{https://arxiv.org/abs/2611.05173}
\showURL{%
\tempurl}


\bibitem[Balasingam et~al\mbox{.}(2026)]%
        {jetstreamv-balasingam26}
\bibfield{author}{\bibinfo{person}{Akhilesh Balasingam},
  \bibinfo{person}{Amadou Ngom}, \bibinfo{person}{Geoffrey~X. Yu}, {and}
  \bibinfo{person}{Tim Kraska}.} \bibinfo{year}{2026}\natexlab{}.
\newblock \bibinfo{title}{{JetStream: Generating Verified Query Accelerators
  for Existing Database Systems}}.
\newblock
\showeprint[arxiv]{2610.20527}~[cs.DB]
\href{https://doi.org/10.48550/arXiv.2610.20527}{doi:\nolinkurl{10.48550/arXiv.2610.20527}}


\bibitem[Bayer and McCreight(1972)]%
        {btree-bayer72}
\bibfield{author}{\bibinfo{person}{Rudolf Bayer} {and}
  \bibinfo{person}{Edward~M. McCreight}.} \bibinfo{year}{1972}\natexlab{}.
\newblock \showarticletitle{Organization and Maintenance of Large Ordered
  Indices}.
\newblock \bibinfo{journal}{\emph{Acta Informatica}}  \bibinfo{volume}{1}
  (\bibinfo{year}{1972}), \bibinfo{pages}{173--189}.
\newblock
\href{https://doi.org/10.1007/BF00288683}{doi:\nolinkurl{10.1007/BF00288683}}


\bibitem[Bingmann(2007)]%
        {stxbtree}
\bibfield{author}{\bibinfo{person}{Timo Bingmann}.}
  \bibinfo{year}{2007}\natexlab{}.
\newblock \bibinfo{title}{{STX B+ Tree}}.
\newblock
\shownote{\url{https://panthema.net/2007/stx-btree/}}.
\newblock


\bibitem[Binna et~al\mbox{.}(2018)]%
        {hot-binna18}
\bibfield{author}{\bibinfo{person}{Robert Binna}, \bibinfo{person}{Eva
  Zangerle}, \bibinfo{person}{Martin Pichl}, \bibinfo{person}{G{\"u}nther
  Specht}, {and} \bibinfo{person}{Viktor Leis}.}
  \bibinfo{year}{2018}\natexlab{}.
\newblock \showarticletitle{{HOT: A Height Optimized Trie Index for Main-Memory
  Database Systems}}. In \bibinfo{booktitle}{\emph{{Proceedings of the 2018
  International Conference on Management of Data}}}
  \emph{(\bibinfo{series}{SIGMOD '18})}. \bibinfo{pages}{521–534}.
\newblock
\showISBNx{9781450347037}
\href{https://doi.org/10.1145/3183713.3196896}{doi:\nolinkurl{10.1145/3183713.3196896}}


\bibitem[Boldi et~al\mbox{.}(2011)]%
        {urls-data2}
\bibfield{author}{\bibinfo{person}{Paolo Boldi}, \bibinfo{person}{Marco Rosa},
  \bibinfo{person}{Massimo Santini}, {and} \bibinfo{person}{Sebastiano Vigna}.}
  \bibinfo{year}{2011}\natexlab{}.
\newblock \showarticletitle{Layered Label Propagation: A MultiResolution
  Coordinate-Free Ordering for Compressing Social Networks}. In
  \bibinfo{booktitle}{\emph{Proceedings of the 20th international conference on
  World Wide Web}}, \bibfield{editor}{\bibinfo{person}{Sadagopan Srinivasan},
  \bibinfo{person}{Krithi Ramamritham}, \bibinfo{person}{Arun Kumar},
  \bibinfo{person}{M.~P. Ravindra}, \bibinfo{person}{Elisa Bertino}, {and}
  \bibinfo{person}{Ravi Kumar}} (Eds.). \bibinfo{publisher}{ACM Press},
  \bibinfo{pages}{587--596}.
\newblock


\bibitem[Boldi and Vigna(2004)]%
        {urls-data1}
\bibfield{author}{\bibinfo{person}{Paolo Boldi} {and}
  \bibinfo{person}{Sebastiano Vigna}.} \bibinfo{year}{2004}\natexlab{}.
\newblock \showarticletitle{The {W}eb{G}raph Framework {I}: {C}ompression
  Techniques}. In \bibinfo{booktitle}{\emph{Proc. of the Thirteenth
  International World Wide Web Conference (WWW 2004)}}. \bibinfo{publisher}{ACM
  Press}, \bibinfo{address}{Manhattan, USA}, \bibinfo{pages}{595--601}.
\newblock


\bibitem[Boldi and Vigna(2007)]%
        {urls-dataset}
\bibfield{author}{\bibinfo{person}{Paolo Boldi} {and}
  \bibinfo{person}{Sebastiano Vigna}.} \bibinfo{year}{2007}\natexlab{}.
\newblock \bibinfo{title}{{URLs Dataset}}.
\newblock
\shownote{\url{https://law.di.unimi.it/webdata/uk-2007-05/}}.
\newblock


\bibitem[Ding et~al\mbox{.}(2020)]%
        {alex-ding20}
\bibfield{author}{\bibinfo{person}{Jialin Ding}, \bibinfo{person}{Umar~Farooq
  Minhas}, \bibinfo{person}{Jia Yu}, \bibinfo{person}{Chi Wang},
  \bibinfo{person}{Jaeyoung Do}, \bibinfo{person}{Yinan Li},
  \bibinfo{person}{Hantian Zhang}, \bibinfo{person}{Badrish Chandramouli},
  \bibinfo{person}{Johannes Gehrke}, \bibinfo{person}{Donald Kossmann},
  \bibinfo{person}{David Lomet}, {and} \bibinfo{person}{Tim Kraska}.}
  \bibinfo{year}{2020}\natexlab{}.
\newblock \showarticletitle{{ALEX: An Updatable Adaptive Learned Index}}. In
  \bibinfo{booktitle}{\emph{{Proceedings of the 2020 ACM SIGMOD International
  Conference on Management of Data}}} (Portland, OR, USA)
  \emph{(\bibinfo{series}{{SIGMOD '20}})}. \bibinfo{pages}{969–984}.
\newblock
\showISBNx{9781450367356}
\href{https://doi.org/10.1145/3318464.3389711}{doi:\nolinkurl{10.1145/3318464.3389711}}


\bibitem[Dittrich et~al\mbox{.}(2021)]%
        {gene-dittrich21}
\bibfield{author}{\bibinfo{person}{Jens Dittrich}, \bibinfo{person}{Joris Nix},
  {and} \bibinfo{person}{Christian Sch{\"o}n}.}
  \bibinfo{year}{2021}\natexlab{}.
\newblock \showarticletitle{The Next 50 Years in Database Indexing or: The Case
  for Automatically Generated Index Structures}.
\newblock \bibinfo{journal}{\emph{Proceedings of the VLDB Endowment}}
  \bibinfo{volume}{15}, \bibinfo{number}{3} (\bibinfo{year}{2021}),
  \bibinfo{pages}{527--540}.
\newblock
\href{https://doi.org/10.14778/3494124.3494136}{doi:\nolinkurl{10.14778/3494124.3494136}}


\bibitem[Ferragina and Vinciguerra(2020)]%
        {pgm-ferragina20}
\bibfield{author}{\bibinfo{person}{Paolo Ferragina} {and}
  \bibinfo{person}{Giorgio Vinciguerra}.} \bibinfo{year}{2020}\natexlab{}.
\newblock \showarticletitle{{The PGM-Index: A Fully-Dynamic Compressed Learned
  Index with Provable Worst-Case Bounds}}.
\newblock \bibinfo{journal}{\emph{{Proceedings of the VLDB Endowment}}}
  \bibinfo{volume}{13}, \bibinfo{number}{8} (\bibinfo{date}{April}
  \bibinfo{year}{2020}), \bibinfo{pages}{1162--1175}.
\newblock
\showISSN{2150-8097}
\href{https://doi.org/10.14778/3389133.3389135}{doi:\nolinkurl{10.14778/3389133.3389135}}


\bibitem[Han et~al\mbox{.}(2026)]%
        {selix-han26}
\bibfield{author}{\bibinfo{person}{Baofu Han}, \bibinfo{person}{Guoyu Hu},
  \bibinfo{person}{Bing Li}, \bibinfo{person}{Xiaokui Xiao},
  \bibinfo{person}{Zhanhao Zhao}, {and} \bibinfo{person}{Beng~Chin Ooi}.}
  \bibinfo{year}{2026}\natexlab{}.
\newblock \showarticletitle{On Self-Designing Learned Indexes}.
\newblock \bibinfo{journal}{\emph{Proceedings of the ACM on Management of
  Data}} \bibinfo{volume}{4}, \bibinfo{number}{3} (\bibinfo{year}{2026}),
  \bibinfo{pages}{219:1--219:25}.
\newblock
\href{https://doi.org/10.1145/3802096}{doi:\nolinkurl{10.1145/3802096}}


\bibitem[Iachnyk et~al\mbox{.}(2026)]%
        {syncompress-iachnyk26}
\bibfield{author}{\bibinfo{person}{Ivan Iachnyk}, \bibinfo{person}{Mihail
  Stoian}, \bibinfo{person}{Luisa Neubauer}, \bibinfo{person}{Ryan Marcus},
  {and} \bibinfo{person}{Andreas Kipf}.} \bibinfo{year}{2026}\natexlab{}.
\newblock \bibinfo{title}{{The Case for Synthesized Data Compression}}.
\newblock
\showeprint[arxiv]{2610.09913}~[cs.DB]
\href{https://doi.org/10.48550/arXiv.2610.09913}{doi:\nolinkurl{10.48550/arXiv.2610.09913}}


\bibitem[Idreos et~al\mbox{.}(2018)]%
        {datacalculator-idreos18}
\bibfield{author}{\bibinfo{person}{Stratos Idreos}, \bibinfo{person}{Kostas
  Zoumpatianos}, \bibinfo{person}{Brian Hentschel}, \bibinfo{person}{Michael~S.
  Kester}, {and} \bibinfo{person}{Demi Guo}.} \bibinfo{year}{2018}\natexlab{}.
\newblock \showarticletitle{The Data Calculator: Data Structure Design and Cost
  Synthesis from First Principles and Learned Cost Models}. In
  \bibinfo{booktitle}{\emph{Proceedings of the ACM SIGMOD International
  Conference on Management of Data}}. \bibinfo{pages}{535--550}.
\newblock
\href{https://doi.org/10.1145/3183713.3199671}{doi:\nolinkurl{10.1145/3183713.3199671}}


\bibitem[Kaggle(2026)]%
        {examiner-dataset}
\bibfield{author}{\bibinfo{person}{Kaggle}.} \bibinfo{year}{2026}\natexlab{}.
\newblock \bibinfo{title}{{Examiner Dataset}}.
\newblock
\shownote{\url{https://www.kaggle.com/datasets/therohk/examine-the-examiner}}.
\newblock


\bibitem[Kim et~al\mbox{.}(2010)]%
        {fast-kim10}
\bibfield{author}{\bibinfo{person}{Changkyu Kim}, \bibinfo{person}{Jatin
  Chhugani}, \bibinfo{person}{Nadathur Satish}, \bibinfo{person}{Eric Sedlar},
  \bibinfo{person}{Anthony~D. Nguyen}, \bibinfo{person}{Tim Kaldewey},
  \bibinfo{person}{Victor~W. Lee}, \bibinfo{person}{Scott~A. Brandt}, {and}
  \bibinfo{person}{Pradeep Dubey}.} \bibinfo{year}{2010}\natexlab{}.
\newblock \showarticletitle{{FAST: Fast Architecture Sensitive Tree Search on
  Modern CPUs and GPUs}}. In \bibinfo{booktitle}{\emph{Proceedings of the ACM
  SIGMOD International Conference on Management of Data}}
  \emph{(\bibinfo{series}{{SIGMOD~'10}})}. \bibinfo{pages}{339--350}.
\newblock
\href{https://doi.org/10.1145/1807167.1807206}{doi:\nolinkurl{10.1145/1807167.1807206}}


\bibitem[Kipf et~al\mbox{.}(2019)]%
        {sosd-kipf19}
\bibfield{author}{\bibinfo{person}{Andreas Kipf}, \bibinfo{person}{Ryan
  Marcus}, \bibinfo{person}{Alexander van Renen}, \bibinfo{person}{Mihail
  Stoian}, \bibinfo{person}{Alfons Kemper}, \bibinfo{person}{Tim Kraska}, {and}
  \bibinfo{person}{Thomas Neumann}.} \bibinfo{year}{2019}\natexlab{}.
\newblock \showarticletitle{SOSD: A Benchmark for Learned Indexes}.
\newblock \bibinfo{journal}{\emph{{NeurIPS Workshop on Machine Learning for
  Systems}}} (\bibinfo{year}{2019}).
\newblock


\bibitem[Kipf et~al\mbox{.}(2020)]%
        {radixspline-kipf20}
\bibfield{author}{\bibinfo{person}{Andreas Kipf}, \bibinfo{person}{Ryan
  Marcus}, \bibinfo{person}{Alexander {van Renen}}, \bibinfo{person}{Mihail
  Stoian}, \bibinfo{person}{Alfons Kemper}, \bibinfo{person}{Tim Kraska}, {and}
  \bibinfo{person}{Thomas Neumann}.} \bibinfo{year}{2020}\natexlab{}.
\newblock \showarticletitle{{RadixSpline: A Single-Pass Learned Index}}. In
  \bibinfo{booktitle}{\emph{{Proceedings of the Third International Workshop on
  Exploiting Artificial Intelligence Techniques for Data Management}}}
  \emph{(\bibinfo{series}{{{aiDM}} @ {{SIGMOD}} '20})}. \bibinfo{pages}{1--5}.
\newblock
\showISBNx{978-1-4503-8029-4}
\href{https://doi.org/10.1145/3401071.3401659}{doi:\nolinkurl{10.1145/3401071.3401659}}


\bibitem[Kraska et~al\mbox{.}(2018)]%
        {learnedindex-kraska18}
\bibfield{author}{\bibinfo{person}{Tim Kraska}, \bibinfo{person}{Alex Beutel},
  \bibinfo{person}{Ed~H. Chi}, \bibinfo{person}{Jeffrey Dean}, {and}
  \bibinfo{person}{Neoklis Polyzotis}.} \bibinfo{year}{2018}\natexlab{}.
\newblock \showarticletitle{{The Case for Learned Index Structures}}. In
  \bibinfo{booktitle}{\emph{{Proceedings of the 2018 International Conference
  on Management of Data}}} \emph{(\bibinfo{series}{{SIGMOD~'18}})}.
  \bibinfo{publisher}{ACM}, \bibinfo{address}{New York, NY, USA}.
\newblock
\showISBNx{978-1-4503-4703-7}
\href{https://doi.org/10.1145/3183713.3196909}{doi:\nolinkurl{10.1145/3183713.3196909}}


\bibitem[Lao and Trummer(2026)]%
        {gendbv-lao26}
\bibfield{author}{\bibinfo{person}{Jiale Lao} {and} \bibinfo{person}{Immanuel
  Trummer}.} \bibinfo{year}{2026}\natexlab{}.
\newblock \bibinfo{title}{{Stop Handcrafting Your Engine! GenDB-V: Towards
  AI-Generated and Formally Verified Database Systems}}.
\newblock
\showeprint[arxiv]{2611.02779}~[cs.DB]
\urldef\tempurl%
\url{https://arxiv.org/abs/2611.02779}
\showURL{%
\tempurl}


\bibitem[Lattuada et~al\mbox{.}(2023)]%
        {verus-lattuada23}
\bibfield{author}{\bibinfo{person}{Andrea Lattuada}, \bibinfo{person}{Travis
  Hance}, \bibinfo{person}{Chanhee Cho}, \bibinfo{person}{Matthias Brun},
  \bibinfo{person}{Isitha Subasinghe}, \bibinfo{person}{Yi Zhou},
  \bibinfo{person}{Jon Howell}, \bibinfo{person}{Bryan Parno}, {and}
  \bibinfo{person}{Chris Hawblitzel}.} \bibinfo{year}{2023}\natexlab{}.
\newblock \showarticletitle{{Verus: Verifying Rust Programs using Linear Ghost
  Types}}.
\newblock \bibinfo{journal}{\emph{Proc. ACM Program. Lang.}}
  \bibinfo{volume}{7}, \bibinfo{number}{OOPSLA1}, Article
  \bibinfo{articleno}{85} (\bibinfo{date}{April} \bibinfo{year}{2023}),
  \bibinfo{numpages}{30}~pages.
\newblock
\href{https://doi.org/10.1145/3586037}{doi:\nolinkurl{10.1145/3586037}}


\bibitem[Leis et~al\mbox{.}(2013)]%
        {art-leis13}
\bibfield{author}{\bibinfo{person}{Viktor Leis}, \bibinfo{person}{Alfons
  Kemper}, {and} \bibinfo{person}{Thomas Neumann}.}
  \bibinfo{year}{2013}\natexlab{}.
\newblock \showarticletitle{{The Adaptive Radix Tree: ARTful Indexing for
  Main-Memory Databases}}. In \bibinfo{booktitle}{\emph{Proceedings of the 2013
  IEEE 29th International Conference on Data Engineering}}
  \emph{(\bibinfo{series}{{ICDE~'13}})}. \bibinfo{pages}{38--49}.
\newblock
\href{https://doi.org/10.1109/ICDE.2013.6544812}{doi:\nolinkurl{10.1109/ICDE.2013.6544812}}


\bibitem[Liu et~al\mbox{.}(2026)]%
        {jitsys-liu26}
\bibfield{author}{\bibinfo{person}{Shu Liu}, \bibinfo{person}{Alexander
  Krentsel}, \bibinfo{person}{Shubham Agarwal}, \bibinfo{person}{Mert Cemri},
  \bibinfo{person}{Ziming Mao}, \bibinfo{person}{Soujanya Ponnapalli},
  \bibinfo{person}{Alexandros~G. Dimakis}, \bibinfo{person}{Sylvia Ratnasamy},
  \bibinfo{person}{Matei Zaharia}, \bibinfo{person}{Aditya Parameswaran}, {and}
  \bibinfo{person}{Ion Stoica}.} \bibinfo{year}{2026}\natexlab{}.
\newblock \bibinfo{title}{{The Time is Here for Just-in-Time Systems:
  Challenges and Opportunities}}.
\newblock
\showeprint[arxiv]{2605.24096}~[cs.DB]
\urldef\tempurl%
\url{https://arxiv.org/abs/2605.24096}
\showURL{%
\tempurl}


\bibitem[Mao et~al\mbox{.}(2012)]%
        {masstree-mao12}
\bibfield{author}{\bibinfo{person}{Yandong Mao}, \bibinfo{person}{Eddie
  Kohler}, {and} \bibinfo{person}{Robert~Tappan Morris}.}
  \bibinfo{year}{2012}\natexlab{}.
\newblock \showarticletitle{Cache craftiness for fast multicore key-value
  storage}. In \bibinfo{booktitle}{\emph{Proceedings of the 7th ACM European
  Conference on Computer Systems}} (Bern, Switzerland)
  \emph{(\bibinfo{series}{EuroSys '12})}. \bibinfo{pages}{183–196}.
\newblock
\showISBNx{9781450312233}
\href{https://doi.org/10.1145/2168836.2168855}{doi:\nolinkurl{10.1145/2168836.2168855}}


\bibitem[Marcus et~al\mbox{.}(2020)]%
        {sosd-marcus20}
\bibfield{author}{\bibinfo{person}{Ryan Marcus}, \bibinfo{person}{Andreas
  Kipf}, \bibinfo{person}{Alexander van Renen}, \bibinfo{person}{Mihail
  Stoian}, \bibinfo{person}{Sanchit Misra}, \bibinfo{person}{Alfons Kemper},
  \bibinfo{person}{Thomas Neumann}, {and} \bibinfo{person}{Tim Kraska}.}
  \bibinfo{year}{2020}\natexlab{}.
\newblock \showarticletitle{Benchmarking Learned Indexes}.
\newblock \bibinfo{journal}{\emph{{Proceedings of the VLDB Endowment}}}
  \bibinfo{volume}{14}, \bibinfo{number}{1} (\bibinfo{year}{2020}),
  \bibinfo{pages}{1--13}.
\newblock


\bibitem[Morrison(1968)]%
        {patriciatrie-morrison68}
\bibfield{author}{\bibinfo{person}{Donald~R. Morrison}.}
  \bibinfo{year}{1968}\natexlab{}.
\newblock \showarticletitle{PATRICIA—Practical Algorithm To Retrieve
  Information Coded in Alphanumeric}.
\newblock \bibinfo{journal}{\emph{J. ACM}} \bibinfo{volume}{15},
  \bibinfo{number}{4} (\bibinfo{date}{Oct.} \bibinfo{year}{1968}),
  \bibinfo{pages}{514–534}.
\newblock
\showISSN{0004-5411}
\href{https://doi.org/10.1145/321479.321481}{doi:\nolinkurl{10.1145/321479.321481}}


\bibitem[{OpenAI}(2026)]%
        {gpt-6.1-sol}
\bibfield{author}{\bibinfo{person}{{OpenAI}}.} \bibinfo{year}{2026}\natexlab{}.
\newblock \bibinfo{title}{GPT-6.1 Sol System Card}.
\newblock
\shownote{\url{https://cdn.openai.com/pdf/38e3efcf-545e-44cd-99ec-2b7eb395f4cc/oai_GPT_6_1_Sol.pdf}}.
\newblock


\bibitem[Rao and Ross(2000)]%
        {csbtree-rao00}
\bibfield{author}{\bibinfo{person}{Jun Rao} {and} \bibinfo{person}{Kenneth~A.
  Ross}.} \bibinfo{year}{2000}\natexlab{}.
\newblock \showarticletitle{Making {B+}-Trees Cache Conscious in Main Memory}.
  In \bibinfo{booktitle}{\emph{Proceedings of the ACM SIGMOD International
  Conference on Management of Data}}. \bibinfo{pages}{475--486}.
\newblock
\href{https://doi.org/10.1145/342009.335449}{doi:\nolinkurl{10.1145/342009.335449}}


\bibitem[Spector et~al\mbox{.}(2021)]%
        {radixstringspline-spector21}
\bibfield{author}{\bibinfo{person}{Benjamin Spector}, \bibinfo{person}{Andreas
  Kipf}, \bibinfo{person}{Kapil Vaidya}, \bibinfo{person}{Chi Wang},
  \bibinfo{person}{Umar~Farooq Minhas}, {and} \bibinfo{person}{Tim Kraska}.}
  \bibinfo{year}{2021}\natexlab{}.
\newblock \showarticletitle{Bounding the {{Last Mile}}: {{Efficient Learned
  String Indexing}}}. In \bibinfo{booktitle}{\emph{3rd {{International
  Workshop}} on {{Applied AI}} for {{Database Systems}} and {{Applications}}}}
  \emph{(\bibinfo{series}{{{AIDB}}@{{VLDB}} '21})}.
  \bibinfo{address}{Copenhagen, Denmark}.
\newblock
\showeprint[arxiv]{2111.14905}~[cs.DB]
\href{https://doi.org/10.48550/arXiv.2111.14905}{doi:\nolinkurl{10.48550/arXiv.2111.14905}}


\bibitem[Wang et~al\mbox{.}(2020)]%
        {sindex-wang20}
\bibfield{author}{\bibinfo{person}{Youyun Wang}, \bibinfo{person}{Chuzhe Tang},
  \bibinfo{person}{Zhaoguo Wang}, {and} \bibinfo{person}{Haibo Chen}.}
  \bibinfo{year}{2020}\natexlab{}.
\newblock \showarticletitle{SIndex: a scalable learned index for string keys}.
  In \bibinfo{booktitle}{\emph{{Proceedings of the 11th ACM SIGOPS Asia-Pacific
  Workshop on Systems}}} (Tsukuba, Japan)
  \emph{(\bibinfo{series}{{APSys~'20}})}. \bibinfo{pages}{17–24}.
\newblock
\showISBNx{9781450380690}
\href{https://doi.org/10.1145/3409963.3410496}{doi:\nolinkurl{10.1145/3409963.3410496}}


\bibitem[Wehrstein et~al\mbox{.}(2026a)]%
        {bespokeolap-wehrstein26}
\bibfield{author}{\bibinfo{person}{Johannes Wehrstein}, \bibinfo{person}{Timo
  Eckmann}, \bibinfo{person}{Matthias Jasny}, {and} \bibinfo{person}{Carsten
  Binnig}.} \bibinfo{year}{2026}\natexlab{a}.
\newblock \showarticletitle{{Bespoke OLAP: Synthesizing Workload-Specific
  One-Size-Fits-One Database Engines}}.
\newblock \bibinfo{journal}{\emph{{Proceedings of the VLDB Endowment}}}
  \bibinfo{volume}{19}, \bibinfo{number}{11} (\bibinfo{date}{Sept.}
  \bibinfo{year}{2026}), \bibinfo{pages}{3759–3771}.
\newblock
\showISSN{2150-8097}
\href{https://doi.org/10.14778/3836663.3836723}{doi:\nolinkurl{10.14778/3836663.3836723}}


\bibitem[Wehrstein et~al\mbox{.}(2026b)]%
        {bespokecard-wehrstein26}
\bibfield{author}{\bibinfo{person}{Johannes Wehrstein}, \bibinfo{person}{Anton
  Winter}, \bibinfo{person}{Timo Eckmann}, {and} \bibinfo{person}{Carsten
  Binnig}.} \bibinfo{year}{2026}\natexlab{b}.
\newblock \showarticletitle{{Bespoke-Card: Why Tune When You Can Generate?
  Synthesizing Workload-Specific Cardinality Estimators}}. In
  \bibinfo{booktitle}{\emph{{VLDB 2026 Workshop: Applied AI for Database
  Systems and Applications}}} \emph{(\bibinfo{series}{{{AIDB}}@{{VLDB}} '26})}.
  \bibinfo{address}{Boston, MA}.
\newblock
\href{https://doi.org/10.48550/ARXIV.2606.09361}{doi:\nolinkurl{10.48550/ARXIV.2606.09361}}


\bibitem[Wikipedia(2026)]%
        {wiki-dataset}
\bibfield{author}{\bibinfo{person}{Wikipedia}.}
  \bibinfo{year}{2026}\natexlab{}.
\newblock \bibinfo{title}{{English Wikipedia Article Titles}}.
\newblock
\shownote{\url{https://dumps.wikimedia.org/enwiki/}}.
\newblock


\bibitem[Wu et~al\mbox{.}(2022)]%
        {dynamicindex-wu22}
\bibfield{author}{\bibinfo{person}{Sai Wu}, \bibinfo{person}{Ying Li},
  \bibinfo{person}{Haoqi Zhu}, \bibinfo{person}{Junbo Zhao}, {and}
  \bibinfo{person}{Gang Chen}.} \bibinfo{year}{2022}\natexlab{}.
\newblock \showarticletitle{Dynamic Index Construction with Deep Reinforcement
  Learning}.
\newblock \bibinfo{journal}{\emph{Data Science and Engineering}}
  \bibinfo{volume}{7}, \bibinfo{number}{2} (\bibinfo{year}{2022}),
  \bibinfo{pages}{87--101}.
\newblock
\href{https://doi.org/10.1007/s41019-022-00186-4}{doi:\nolinkurl{10.1007/s41019-022-00186-4}}


\bibitem[Yang and Chen(2024)]%
        {lits-yang24}
\bibfield{author}{\bibinfo{person}{Yifan Yang} {and} \bibinfo{person}{Shimin
  Chen}.} \bibinfo{year}{2024}\natexlab{}.
\newblock \showarticletitle{LITS: An Optimized Learned Index for Strings}.
\newblock \bibinfo{journal}{\emph{{Proceedings of the VLDB Endowment}}}
  \bibinfo{volume}{17}, \bibinfo{number}{11} (\bibinfo{date}{July}
  \bibinfo{year}{2024}), \bibinfo{pages}{3415–3427}.
\newblock
\showISSN{2150-8097}
\href{https://doi.org/10.14778/3681954.3682010}{doi:\nolinkurl{10.14778/3681954.3682010}}


\end{thebibliography}

\end{document}